\documentclass{article}
\usepackage[english]{babel}
\usepackage[letterpaper,top=2cm,bottom=2cm,left=3cm,right=3cm,marginparwidth=1.75cm]{geometry}
\usepackage[dvipsnames]{xcolor}
\usepackage[intlimits]{amsmath}
\usepackage{amsxtra}
\usepackage{amsthm}
\usepackage{amssymb}
\usepackage{appendix}
\usepackage{centernot}
\usepackage{colonequals}
\usepackage{amsfonts}
\usepackage{mathtools}
\usepackage{graphicx}
\usepackage{pgf}
\usepackage[colorlinks=true,linktoc=all,linkcolor=blue,citecolor=purple,urlcolor=red, backref=page]{hyperref}
\usepackage[capitalise,noabbrev,nameinlink]{cleveref}
\usepackage{tikz}
\usepackage{tikz-cd}
\usetikzlibrary{arrows, matrix, graphs, quotes}
\usepackage{adjustbox}
\usepackage{hyphenat}
\usepackage{rotating}
\usepackage{color}
\usepackage{comment}
\usepackage{csquotes}
\usepackage[linesnumbered,ruled,vlined]{algorithm2e}
\SetEndCharOfAlgoLine{}
\usepackage[many]{tcolorbox}
\usepackage{enumitem}
\usepackage{verbatim}
\usepackage{natbib}

\usepackage[colorinlistoftodos,prependcaption,textsize=tiny]{todonotes}

\usepackage{setspace}
\usepackage[printonlyused]{acronym}
\usepackage{setspace}
\usepackage{url}

\newtheorem{theorem}{Theorem}[section]
\newtheorem{claim}[theorem]{Claim}
\newtheorem{prop}[theorem]{Proposition}
\newtheorem{remark}[theorem]{Remark}
\newtheorem{lemma}[theorem]{Lemma}
\newtheorem{observation}[theorem]{Observation}

\newtheorem{definition}[theorem]{Definition}

\crefname{algocf}{Algorithm}{Algorithms}
\crefname{enumi}{Step}{Steps}
\crefname{algocfline}{Step}{Steps}
\crefname{footnote}{Footnote}{Footnotes}

\def\inparen#1{\left( #1 \right)}
\def\insquare#1{\left[ #1 \right]}

\newcommand{\abs}[1]{\mathopen{}\mathclose\bgroup\left\lvert#1\right\rvert\egroup}
\def\floor#1{\lfloor #1 \rfloor}
\def\ceil#1{\lceil #1 \rceil}

\newcommand{\linkstep}[1]{\hypersetup{linkcolor=purple}\hyperref[#1]{Step~\ref*{#1}}\hypersetup{linkcolor=blue}}

\usepackage{enumitem}
\newlist{glist}{enumerate}{1}
\setlist[glist,1]{label=\mbox{\boldmath$G_{\arabic*}$:}, ref=G_{\arabic*}}

\newlist{hlist}{enumerate}{1}
\setlist[hlist,1]{label=\mbox{\boldmath$H_{\arabic*}$:}, ref=H_{\arabic*}}

\newlist{tlist}{enumerate}{1}
\setlist[tlist,1]{label=\mbox{\boldmath$T_{\arabic*}$:}, ref=T_{\arabic*}}

\newlist{blist}{enumerate}{1}
\setlist[blist,1]{label=\mbox{\boldmath$B_{\arabic*}$:}, ref=B_{\arabic*}}

\newcommand{\E}{\mathbb{E}}

\newcommand{\ep}{\varepsilon}

\newcommand{\agree}{\operatorname{Agree}}
\newcommand{\ceq}{\coloneq}

\newcommand{\upd}{\operatorname{Update}}

\makeatletter
\@ifundefined{theorem}{\newtheorem{theorem}{Theorem}}{}
\@ifundefined{lemma}{\newtheorem{lemma}{Lemma}}{}
\@ifundefined{proposition}{}{}
\@ifundefined{claim}{}{}
\@ifundefined{definition}{\newtheorem{definition}{Definition}}{}
\makeatother

\newcommand{\ignore}[1]{}

\title{Testing Permutation Pattern Properties on Arrays with Few Distinct Values}
\author{%
   Harish Chandramouleeswaran\\
    Chennai Mathematical Institute, India\\
    \texttt{harishc@cmi.ac.in} \\
    \and
    Gopinath Mishra\\
    Institute of Mathematical Sciences, India\\
    \texttt{gopinath@imsc.res.in} \\
    \and
    Nithin Varma\\
    University of Cologne, Germany\\
    \texttt{varma@cs.uni-koeln.de}
}
\date{}
\begin{document}
\maketitle

\begin{abstract}
Given a real-valued array $A$ of length $n$ and a permutation $\pi: [k] \to [k]$, the array contains a $\pi$-appearance if there are $k$ indices $x_1,\ldots,x_k \in [n]$ in the increasing order such that $A[x_i] < A[x_j]$ if and only if $\pi(i) < \pi(j)$ for all $i,j \in [k]$. The complexity of algorithms that test whether a given array is free of $\pi$-appearances or whether it is $\varepsilon$-far from being free of $\pi$-appearances is typically parameterized in terms of $n$, $k$, and $\ep$.

In this paper, we parameterize the complexity of testing permutation pattern properties of an array in terms of the number of distinct values $r$ in the array. We show that a family of $\delta$-testers for $\pi$-freeness with query bound $q(n,k,\delta)$ and time bound $t(n,k,\delta)$ can be used in a black-box fashion to obtain an $\varepsilon$-tester for $\pi$-freeness that makes $O(q(\ell,k,\varepsilon/2))$ queries and runs in $O(t(\ell,k,\varepsilon/2))$ time on arrays promised to contain at most $r$ distinct values, where $\ell =  O\left(\frac{kr^{k-1}}{\varepsilon^2} \log \left(\frac{2r}{\varepsilon}\right)\right)$.
Directly applying our result gives a $\pi$-freeness tester with complexity $\tilde{O}(r^{o(1)})$ for general $\pi$ of constant length, and a tester of adaptive complexity $O(\log r)$ for monotone $\pi$ of constant length, for fixed $\varepsilon$.

Prior to our work, a tester with query and time complexity parameterized by $r$ was known due to Pallavoor, Raskhodnikova, and Varma (ITCS 2017, ACM ToCT 2018), who obtained an $O(\log r)$-query tester for sortedness of arrays, an important special case of permutation pattern freeness. Our reduction extends this dependence on the image size to every fixed permutation pattern.
\end{abstract}
\pagenumbering{roman}

\newpage

\pagenumbering{arabic}
\setcounter{page}{1}


\section{Introduction}

Detecting the presence of permutation patterns in inputs is a fundamental computational problem. For real-valued arrays, $(2,1)$-freeness is sortedness, and $(1,2)$-freeness is sortedness in the reverse value order. More generally, given a real-valued array $A$ of length $n$ and a permutation $\pi: [k] \to [k]$, the array contains a $\pi$-appearance if there are $k$ indices $x_1,\ldots,x_k \in [n]$ in the increasing order such that $A[x_i] < A[x_j]$ if and only if $\pi(i) < \pi(j)$ for all $i, j \in [k]$. In other words, the array values at a $\pi$-appearance respect the relative ordering of values in $\pi$. The array is said to be $\pi$-free if it contains no $\pi$-appearance. 

While determining whether a given array contains a $\pi$-appearance requires $\Omega(n)$ time, efficient sublinear-time algorithms exist for nontrivial relaxations of the problem. Specifically, consider the problem of permutation pattern freeness in the property testing framework: the goal is to determine, with probability at least $2/3$, whether a given array $A$ is $\pi$-free or whether at least $\varepsilon n$ array values need to be modified in order to make it $\pi$-free. A systematic study of this problem was initiated by Newman, Rabinovich, Rajendraprasad and Sohler~\cite{NewmanRRS19}. For monotone patterns $\pi = (k,k-1, \dots, 1)$ there are adaptive $\pi$-freeness testers with query and time complexity $O_{k,\ep}(\log n)$ ~\cite{NewmanRRS19,Ben-EliezerCLW19,Ben-EliezerLW22}.
For general patterns $\pi$ of constant length $k$,
adaptive testers have complexity $\tilde{O}(n^{o(1)})$~\cite{NewmanV24} for fixed $\ep$.
For fixed $k\geq 3$ and sufficiently small constant $\ep > 0$, the worst-case nonadaptive one-sided query complexity over patterns of length $k$ is $\Theta_{k,\ep}(n^{1 - \frac{1}{k-1}})$~\cite{BC18}.\footnote{A tester is nonadaptive if its queries do not depend on answers to previous queries. It is adaptive otherwise.}  
For the important special case of sortedness, the query complexity is $\Theta(\log n)$ for sufficiently small constant $\ep$~\cite{EKKRV00,F04}. 

In this paper, we study the complexity of $\pi$-freeness testing parameterized by $r$, the number of distinct values. Such a study was initiated by Pallavoor, Raskhodnikova and Varma~\cite{PallavoorRV18}, where they presented a sortedness $\varepsilon$-tester with complexity $O(\log r)$ for constant $\varepsilon \in (0,1)$. For a known codomain $[r]$, Belovs~\cite{B18} gave an $\Omega(\log r / \log \log r)$ lower bound even for adaptive two-sided testers. With only the image-size promise, the $O(\log r)$ query bound is optimal for sufficiently small constant $\ep$ (\cref{rem:lower-bounds}).

Our main result is a general black-box transformation that enables parameterizing the complexity of permutation pattern freeness testing in terms of $r$, the number of distinct values in a given array. 

\begin{theorem}\label{thm:informal-range-reduction}
Let $k\geq 2$ and $\pi\in \mathcal{S}_k$. Suppose that for every distance parameter $\delta\in (0,1)$ there is a $\pi$-freeness tester $T_{\delta}$ with query bound $q(n,k,\delta)$ and time bound $t(n,k,\delta)$ on length-$n$ arrays. Then there is an $\ep$-tester for $\pi$-freeness on arrays with at most $r$ distinct values using
\[
O(q(\ell, k, \ep/2)) \text{ queries,}  \quad O(t(\ell, k, \ep/2)) \text{ time},
\]
where $\ell = O(kr^{k-1} \ep^{-2} \log(2r/\ep))$. The reduction preserves nonadaptivity and one-sided error.\footnote{A tester is one-sided or has one-sided error if it accepts every array that satisfies the property.}
\end{theorem} 

For sortedness, this gives a short alternative proof of the image-size upper bound of \cite{PallavoorRV18}. The same reduction applies to every fixed permutation pattern.

\begin{theorem}\label{thm:informal-monotone-tester}
For every $k\geq 2$ and $\ep\in (0,1)$, there are one-sided testers for $(k,k-1,\ldots,1)$-freeness of real-valued arrays with at most $r$ distinct values. The adaptive tester uses $O_{k,\ep}(\log r)$ queries and time. The nonadaptive tester uses $O_{k,\ep}\!\left((\log {r})^{\lfloor\log_2 k\rfloor}\right)$ queries and time. Both reject every $\ep$-far array with probability at least $2/3$.
\end{theorem}

\begin{theorem}\label{thm:informal-general-pattern}
For every $k\geq 2$, $\pi\in \mathcal{S}_k$, and $\ep\in (0,1)$, there is a one-sided adaptive tester for $\pi$-freeness of real-valued arrays with at most $r$ distinct values. For fixed $k$ and $\ep$, its query and time complexity are $r^{o(1)}$. If $k=3$, both are $\operatorname{polylog}(r)$~\cite{NewmanRRS19, Zhang24}.
\end{theorem}

For fixed $k$ and $\ep$, the preceding results extend the previously known $r$-dependent sortedness upper bound to every permutation pattern. For monotone patterns, both query bounds in \cref{thm:informal-monotone-tester} are tight for sufficiently small constant $\ep$ in their respective models (\cref{rem:lower-bounds}). For arbitrary patterns, the upper bound is $r^{o(1)}$, improving to $\operatorname{polylog}(r)$ for patterns of length three. Determining the tight dependence on $r$ for nonmonotone patterns remains a further question.

Our algorithms run known testers on a random subarray. We emphasize that this random sample is implicitly defined and individual samples are drawn from it as and when they are required in a time-efficient manner.


\subsection{Related Work}

An early example of parameterizing testing complexity by a structural feature of the input is due to Jha and Raskhodnikova~\cite{JhaR13}, who obtained efficient Lipschitz testers for functions $f:[n] \to \mathbb{R}$ by parameterizing the complexity in terms of the image diameter, i.e., $\max_{x,y \in [n]}|f(x) - f(y)|$.
Subsequently Pallavoor, Raskhodnikova and Varma~\cite{PallavoorRV18} formally initiated the study of parameterized property testing, where they focused on monotonicity testing and used the number of distinct values of a function as the parameter. Belovs~\cite{B18} gave adaptive lower bounds, and improved the dependence on $n$ and $\ep$ for sortedness testing. Black, Kalemaj and Raskhodnikova~\cite{BKR20} obtained improved monotonicity testers for real-valued functions over the Boolean hypercube. Newman and Varma~\cite{NewmanV21} designed sublinear-time algorithms to estimate the length of a longest increasing subsequence in arrays whose complexity is expressed as a function of the number of distinct values in the array.
Other structural parameters have also been analyzed; for example, Chakrabarty and Seshadhri~\cite{ChakrabartyS19} used the influence of a Boolean function as a parameter to express the complexity of monotonicity testing of Boolean functions over the Boolean hypercube. Lastly, Lahiri, Newman and Varma~\cite{LahiriNV22} parameterized the complexity of convexity testing of $f:[n] \to \mathbb{R}$ with the parameter being the number of distinct discrete derivatives. 

\subsection{Organization}

\cref{sec:prelims} defines the notation and standard facts used in the proofs. In \cref{sec:overview}, we give a high-level overview of our techniques. \cref{sec:monotone} illustrates some of the key ideas by proving our result for the special case of monotone patterns. \cref{sec:general-patterns-farness-preservation} gives the proof of our result for the case of general patterns.


\section{Preliminaries} \label{sec:prelims}

We write $[n] = \{1,\ldots,n\}$ and let $\mathcal{S}_k$ denote the permutations of $[k]$. For $T\subseteq [n]$, $A|_T$ denotes the entries indexed by $T$ in increasing order of indices. We write $q\leq r$ for the actual number of distinct values in the input, ordered as $v_1 < \cdots < v_q$.

The (normalized) Hamming distance from $A$ to $\pi$-freeness is the minimum fraction of entries that must be changed to obtain a $\pi$-free array. The array is $\ep$-far if this distance is at least $\ep$. On arrays, this equals the minimum fraction of entries that must be deleted to obtain a $\pi$-free subsequence~\cite[Claim~2.1]{NewmanV24}. Thus an $\ep$-far array has no $\pi$-free subsequence longer than $(1-\ep)n$.

An $\ep$-tester for $\pi$-freeness accepts $\pi$-free arrays and rejects $\ep$-far arrays, each with probability at least $2/3$.

If $r < k$, every input is $\pi$-free and can be accepted immediately. In the reductions below, we therefore assume $r\geq k\geq 2$.

\begin{prop}[Hoeffding's inequality~\cite{Hoeffding63}]\label{prop:hoeffding}
    If $X_1,\ldots,X_m$ are independent random variables taking values in $[0,1]$, then for every $t > 0$,
    \[
    \operatorname{Pr}\left[\abs{\frac{1}{m} \sum\limits_{i=1}^m (X_i - \mathbb{E}[X_i])} > t\right]\leq 2 \exp(-2t^2 m).
    \]
\end{prop}

A chain in a poset is a set of pairwise comparable elements, and an antichain is a set of pairwise incomparable elements.

\begin{prop}[Dilworth's theorem~\cite{Dilworth50}]\label{prop:dilworth}
    In a finite poset, the maximum size of an antichain equals the minimum number of chains in a partition of the poset.
\end{prop}

For the array poset, with $x\preceq y$ when $x\leq y$ and $A[x]\leq A[y]$, chains are nondecreasing subsequences and antichains are strictly decreasing subsequences. Hence an array is $(k,k-1,\ldots,1)$-free exactly when its indices can be partitioned into at most $k-1$ nondecreasing subsequences.


\section{Technical Overview} \label{sec:overview}

Our reduction runs a known tester on a short subarray of the input. We choose this subarray by sampling one entry from each of several consecutive parts. The number of parts depends only on $r$, $k$, and $\ep$, so the tester runs on an array whose length is independent of $n$.
 
Let $A$ be the input array of length $n$, and fix a pattern $\pi \in \mathcal{S}_k$. Write $V = \{v_1 < \cdots < v_q\}$ for its distinct values, where $q\leq r$. To form $B$, divide $[n]$ into $\ell$ equal consecutive intervals $I_1,\ldots,I_{\ell}$,\footnote{\label{fn:nondivisibility} If $\ell$ does not divide $n$, replace each entry of $A$ by $\ell$ consecutive copies. The new length $n\ell$ is divisible by $\ell$, and the range is unchanged. The minimum fraction of entries that must be changed also stays the same. Repeating a $\pi$-free repair of $A$ gives a $\pi$-free repair of the longer array with the same fraction of changes.
Conversely, from any $\pi$-free repair of the longer array, build a repair of $A$ by taking one value from each block, in order. If the block still contains the original value, take that value. If all $\ell$ copies were changed, take any value from that block. The resulting array is $\pi$-free, and each changed entry accounts for $\ell$ changes in the longer array. We treat the longer array as the input and answer a query at position $z$ by reading the original entry at position $\ceil{z/\ell}$.}, sample one index independently and uniformly from each interval, and keep the sampled entries in increasing index order. We choose
\[
\ell = O\left(\frac{kr^{k-1}}{\ep^2} \log \left(\frac{2r}{\ep}\right)\right).
\]

If $A$ is $\pi$-free, then $B$ is also $\pi$-free. The main step is to show that if $A$ is far from $\pi$-free, then $B$ is likely to remain far.
We prove that, with probability at least $0.99$,
\[
A \text{ is $\ep$-far from $\pi$-free} \quad \implies \quad B \text{ is $\ep/2$-far from $\pi$-free}.
\]
We can then test $A$ by running the known tester on $B$ with distance parameter $\ep/2$. To prove that $B$ remains far, we first consider how much it can agree with a fixed $\pi$-free array.

\paragraph{From individual repairs to profiles.}
Suppose that $A$ is $\ep$-far from $\pi$-free.
If the sampled subarray $B$ were $\ep/2$-close to $\pi$-freeness, one can repair $B$ to an array $\widetilde{B}$ that agrees with $B$ on more than $(1 - \ep/2)\ell$ entries.
 
We first argue that it suffices to consider repairs with values in $V = \{v_1 < \cdots < v_q\}$. To see this, take any $\pi$-free repair and round each value down to the nearest value in $V$, using $v_1$ for values below $v_1$. This cannot create a $\pi$-appearance, and any entry that already agrees with $B$ is left unchanged. This suggests a natural approach -- bound the probability of high agreement for a fixed candidate $\widetilde{B}$, then take a union bound over all candidates.

Fix a $\pi$-free candidate $\widetilde{B}$. For $a \in [\ell]$, let $X_a$ be the index sampled from the interval $I_a$, so that $B[a] = A[X_a]$. Define $Y_a = \mathbf{1}[A[X_a] = \widetilde{B}[a]]$. The number of entries on which $B$ and $\widetilde{B}$ agree is $\sum_{a=1}^{\ell} Y_a$, and
\[
\mathbb{E}[Y_a] = \Pr[A[X_a] = \widetilde{B}[a]] = \frac{|\{x \in I_a: A[x] = \widetilde{B}[a]\}|}{|I_a|}.
\]

To bound the total expected agreement, extend $\widetilde{B}$ to an array $\widehat{B}$ of length $n$ by setting $\widehat{B}[x] = \widetilde{B}[a]$ for every $x\in I_a$. The array $\widehat{B}$ is $\pi$-free, since the entries of a $\pi$-appearance have distinct values, so any such appearance would use at most one index from each interval and would give an appearance in $\widetilde{B}$.

Since $A$ is $\ep$-far from $\pi$-free, it agrees with the $\pi$-free array $\widehat{B}$ on at most $(1-\ep)n$ entries. Hence
\[
\mathbb{E}\left[\sum_{a = 1}^{\ell} Y_a\right] = \sum_{a = 1}^{\ell} \frac{|\{x \in I_a: A[x] = \widetilde{B}[a]\}|}{n/\ell} = \frac{\ell}{n} \abs{\{x\in [n] : A[x] = \widehat{B}[x]\}} \leq (1-\ep)\cdot \ell.
\]
In the expressions above, we used the fact that each interval has size $n/\ell$. The indices $X_a$ are sampled uniformly and independently at random from the intervals $I_a$, so Hoeffding's inequality (\cref{prop:hoeffding}) gives
\[
\operatorname{Pr}\left[\sum\limits_{a=1}^{\ell} Y_a > (1 - \ep/2)\ell \right]\leq 2 \exp(-\ep^2 \ell/2).
\]
It is not yet feasible to directly take a union bound over all possible $\pi$-free arrays. Indeed, even for a pattern of length $3$, all $2^{\ell}$ arrays over any alphabet with two values are $\pi$-free. Multiplying the bound above by $2^{\ell}$ does not give us anything useful, for any $\ep\in (0,1)$.

In order to deal with this, we instead use shorter descriptions of $\pi$-free subsequences, which we call \emph{profiles}. A profile records the indices where the values change (in the case of sortedness), or where new partial $\pi$-appearances arise (in the case of general patterns). That is, a profile represents progress towards constructing $\pi$-free subsequences, while scanning the array from left to right. While this lets us deal with far fewer options than the set of all $\pi$-free subsequences, it is still not useful to take a union bound over all profiles. Hence, we round (or \emph{coarsen}) a profile by moving each recorded index back to the nearest interval boundary. Since we sample only one entry per part, each such move affects at most one sampled index. We first explain the idea for sortedness.

\paragraph{Value profiles for sortedness.} We first consider sortedness, or $(2,1)$-freeness. Let $V = \{v_1 < v_2 < \cdots < v_q\}$ be the distinct values of $A$, where $q \leq r$. Any sorted subsequence must use some of these values in nondecreasing order. A \emph{value profile} $\Pi$ records the indices where the subsequence makes value jumps. Formally, it is a sequence of integers
\[
0 = b_0 \leq b_1 \leq \cdots \leq b_q = n,
\]
that `asserts' value $v_a$ on $(b_{a-1}, b_a]$. An empty interval lets the profile skip a value -- that is, if $b_{a-1} = b_a$, it means that the value $v_a$ is never used by the subsequence.

We say that an index $x$ \emph{agrees} with $\Pi$ if $A[x]$ is the value asserted at $x$. For $T \subseteq [n]$, let $\operatorname{Agree}_{T}(\Pi)$ denote the number of agreeing indices in $T$.

The agreeing indices form a sorted subsequence because the asserted values are nondecreasing. Conversely, given a sorted subsequence, set $b_0 = 0$ and $b_q = n$, and for each $a\in [q-1]$, set $b_a$ to be the last index in the subsequence with value at most $v_a$, or $0$ if there is no such index. Every index in the subsequence then agrees with the profile.
Therefore,
\[
\underset{\Pi}{\max} \operatorname{Agree}_{[n]}(\Pi) = \text{the length of a longest sorted subsequence of $A$},
\]
where the maximum is over all value profiles. Agreement therefore means that an entry can be retained without contradicting the progress already recorded by the profile.

\paragraph{Extending value profiles to monotone patterns.}
The same viewpoint extends to every monotone pattern. Consider first the decreasing pattern $(k,k-1,\ldots,1)$. By Dilworth's theorem (\cref{prop:dilworth}), a subsequence is $(k,k-1,\ldots,1)$-free if and only if it can be partitioned into at most $k-1$ sorted subsequences. We therefore use a tuple of $k-1$ value profiles, and say that an index agrees with the tuple if it agrees with at least one of its profiles.

The union of the agreeing sets is $(k,k-1,\ldots,1)$-free. Conversely, a Dilworth partition of any $(k,k-1,\ldots,1)$-free subsequence gives a tuple with which every index of the subsequence agrees. Reversing the value order gives the analogous statement for $(1,2,\ldots,k)$. Thus, $k-1$ value profiles suffice for every monotone pattern of length $k$.

\paragraph{Prefix profiles for general patterns.}
For a general pattern $\pi$, we record which value tuples we have seen as proper prefixes of a possible $\pi$-appearance. This is a natural analog of `value jumps' in the sortedness case, but applied to a general pattern appearance.

Formally, let $\mathcal{U}_{\pi,q}$ denote the set of proper prefixes of tuples over $\{v_1, v_2, \dots, v_q\}$ that realize $\pi$, including the empty prefix. These are all the possible ways to make progress towards seeing a $\pi$-appearance without actually completing one, using the values at hand. Let $D_{\pi,q} \coloneq \abs{\mathcal{U}_{\pi,q}}$. Each proper prefix has length at most $k-1$, so
\[
D_{\pi,q} \leq \sum\limits_{j=0}^{k-1} q^j \leq 2r^{k-1}.
\]
As we scan a subsequence from left to right, we keep a set $R$ of the value prefixes we have seen as subsequences so far.

A prefix profile records the sets of seen prefixes
$R_0 \subsetneq R_1 \subsetneq \cdots \subsetneq R_s$ and the positions where they change. We call these indices \emph{cut points}. At a cut point, the profile still uses the old set of prefixes. Just after it, the profile adds the new prefixes formed by the value at that index. Each change adds at least one prefix, so there are at most $D_{\pi,q}$ cut points. We say that an index \emph{agrees} with the profile if reading its value with the current set neither adds a new prefix nor completes a $\pi$-appearance.

The agreeing indices form a $\pi$-free subsequence. As we read them from left to right, every prefix they form belongs to the current seen set. This holds because the sets only grow and an agreeing entry adds nothing outside the current set, by definition. If these indices contained a $\pi$-appearance, its last entry would complete it and so could not agree with the profile.

Conversely, scan any $\pi$-free subsequence $T$ and record its prefix sets and cut points. Every index of $T$ agrees with this profile except possibly the indices where the set changes. There are at most $D_{\pi,q}$ such indices. Thus, if $L_{\pi}(A)$ is the length of a longest $\pi$-free subsequence of $A$, then
\[
L_{\pi}(A) - D_{\pi,q} \leq \underset{\Pi}{\max} \operatorname{Agree}_{[n]}(\Pi) \leq L_{\pi}(A).
\]

\paragraph{Coarse profiles.}
Taking a union bound over all possible profiles is not useful. Indeed, each cut point can be any index in $[n]$, giving roughly $n^{D_{\pi,q}}$ choices for the set of cut points alone.

Use the same $\ell$ consecutive parts as in the sampling step, where
\[
    \ell = O\left(\frac{kr^{k-1}}{\ep^2} \log \left(\frac{2r}{\ep}\right)\right).
\]
Move each cut point back to its nearest part boundary and keep the same sequence of prefix sets. This can change the profile only within the parts where a cut point was moved. The resulting descriptions are called \emph{coarse profiles}. It can be seen that there can be at most $((D_{\pi,q}+1)(\ell+1))^{D_{\pi,q}}$ coarse profiles.

For each coarse profile, the agreeing indices still form a $\pi$-free subsequence. If $A$ is $\ep$-far, the profile therefore agrees with at most $(1-\ep)n$ indices. Since we sample independently from the parts, Hoeffding's inequality ensures that not too many indices from the sample agree with this profile. With a large enough choice of $\ell$, we can take a union bound over all coarse profiles.

Now take any $\pi$-free subsequence of the sample. Its prefix profile may lose up to $D_{\pi,q}$ indices at the cut points. Coarsening can lose up to $D_{\pi,q}$ more, since each part contains just one sampled index. Thus a long $\pi$-free subsequence of the sample would give a coarse profile with a large number of indices from the sample agreeing with it. The union bound rules this out with high probability.

\paragraph{Per-part sampling.}
We draw each sample only when the tester needs it. The $a$th entry of $B$ comes from the $a$th part of $[n]$. So, on the first query to $B[a]$, we sample an index uniformly at random from the $a$th part of $[n]$, query $A$ there, and store the answer. On later queries to $B[a]$, we return the stored answer. This lets us run the tester without first drawing and sorting all $\ell$ sampled indices. This lazy per-part sampling preserves not only the query complexity of the tester on $B$, but also its running time.


\section{Testing monotone pattern freeness on bounded-range arrays}\label{sec:monotone}

In this section, we prove \Cref{thm:informal-monotone-tester}. We give the proof for the decreasing pattern $(k, k-1, \ldots, 1)$; the increasing pattern follows by reversing the order of the values. Our tester applies the domain reduction from \cref{sec:overview} and then invokes one of the following testers for arrays of unrestricted range.

\begin{prop}\cite{Ben-EliezerCLW19,Ben-EliezerLW22}\label{prop:known-monotone-tester-unbounded}
For every integer $k \geq 2$ and $\ep \in (0,1)$, there are one-sided error testers for $(k,k-1,\ldots,1)$-freeness of a real-valued array of length $n$ with the following guarantees. After constant amplification, each tester rejects an $\ep$-far array with probability at least $4/5$.
\begin{enumerate}
    \item The \emph{nonadaptive} tester has query and time complexity
    \[
    O_{k,\ep}\!\left((\log n)^{\lfloor \log_2 k \rfloor}\right).
    \]
    \item The \emph{adaptive} tester has query and time complexity
    \[
    O_{k,\ep}(\log n).
    \]
\end{enumerate}
\end{prop}

Set $h := k-1$. Choose an integer $\ell$ satisfying $\frac{\ep^2 \ell}{8} \geq hr \log(\ell+1) + \log 200$. We may choose
\[
\ell = O\left(\frac{kr}{\ep^2} \log \left(\frac{kr}{\ep}\right)\right).
\]

The tester is given in \Cref{algo:k-pattern-sampled}.

\begin{algorithm}[ht]
\SetAlgoNoLine
\SetKw{KwRet}{Return}
\caption{A bounded-range tester for \texorpdfstring{$(k,k-1,\ldots,1)$}{(k,k-1,...,1)}-freeness}\label{algo:k-pattern-sampled}
\KwIn{Query access to a real-valued array $A$ of length $n$; an upper bound $r$ on the number of distinct values; pattern length $k$; distance parameter $\ep\in(0,1)$; a black-box tester $\mathsf{T}$ from \Cref{prop:known-monotone-tester-unbounded}.}
\KwOut{Accept if $A$ is $(k,k-1,\ldots,1)$-free; reject with probability at least $2/3$ if $A$ is $\ep$-far from $(k,k-1,\ldots,1)$-free.}

Partition $[n]$ into $\ell$ equal consecutive parts $P_1,P_2,\ldots,P_\ell$. Recall that we may assume that $\ell$ divides $n$ without loss of generality, by \cref{fn:nondivisibility}.

Let $B$ be the array obtained by sampling one index uniformly from each part, but do not draw these samples in advance.

Run $\mathsf{T}$ on $B$ with distance parameter $\ep/2$. When $\mathsf{T}$ first queries $B[t]$, sample $s_t$ uniformly from $P_t$, query $A[s_t]$, and store the answer.

\KwRet{the output of $\mathsf{T}$}.
\end{algorithm}

The tester has perfect completeness. If $A$ is $(k,k-1,\ldots,1)$-free, then so is every subarray of $A$, including $B$. The one-sided tester $\mathsf{T}$ therefore always accepts.

We next prove soundness, using the convention of \cref{fn:nondivisibility}, so that $\ell$ divides the working length $n$. We partition $[n]$ into $\ell$ equal consecutive parts $P_1,\ldots,P_\ell$, each of length $L = n/\ell$, and sample one index $s_j$ uniformly at random from each part $P_j$. Let $S \ceq \{s_1,\ldots,s_\ell\}$. The sampled array $B$ is $A$ restricted to $S$, with the indices taken in increasing order.

We first state a concentration bound tailored to the per-part sampling used in the proof. It follows directly from Hoeffding's inequality (\cref{prop:hoeffding}).

\begin{lemma}\label{lem:one-per-part-concentration}
Let $S = \{s_1, \dots, s_\ell\}$ be as defined above, and fix $U \subseteq [n]$.
Then, for every $t > 0$,
\[
\Pr\insquare{\abs{\frac{\abs{S \cap U}}{\ell} - \frac{\abs{U}}{n}} > t}
\leq 2 \exp\inparen{-2 t^2 \ell}.
\]
\end{lemma}

\begin{proof}
For each $j \in [\ell]$, let $X_j$ be the indicator of the event
$s_j \in U$. We have $|S \cap U| = \sum_{j = 1}^{\ell} X_j$ and
\[
\E\insquare{\frac{1}{\ell} \sum_{j=1}^{\ell} X_j}
= \frac{1}{\ell} \sum_{j=1}^{\ell} \frac{\abs{U \cap P_j}}{L}
= \frac{\abs{U}}{n},
\]
where $L = n/\ell$. 
As $X_1,X_2,\ldots,X_{\ell}$ are independent Bernoulli random variables, the claim now follows from Hoeffding's inequality.
\end{proof}

As discussed in \cref{sec:overview}, a \emph{value profile} records the progress of a nondecreasing subsequence through the distinct values of $A$. We now formalize this idea.

Let the distinct values of $A$ be $v_1 < v_2 < \cdots < v_q$, where $q \leq r$.

\begin{definition}[Value profile]\label{def:exact-profile}
A \emph{value profile} is a tuple of integers $\Pi = (b_0, b_1, \ldots, b_q)$ such that
\[
0 = b_0 \leq b_1 \leq \cdots \leq b_q = n.
\]
The profile asserts value $v_a$ on $(b_{a-1}, b_a]$. An index $x$ \emph{agrees} with $\Pi$ if $A[x]=v_a$ and $b_{a-1}<x\leq b_a$ for some $a\in [q]$. The indices $b_0,\ldots,b_q$ are the \emph{cut points} of $\Pi$. For $T\subseteq [n]$, let $\agree_T(\Pi)$ denote the number of indices in $T$ that agree with $\Pi$.
\end{definition}

The following lemma governs the exact connection between profiles and nondecreasing subsequences.

\begin{lemma}\label{lem:profile-sortedness}
For every $T\subseteq [n]$, the length of a longest nondecreasing subsequence of $A$ induced by $T$ is
\[
\max_{\Pi} \agree_{T}(\Pi),
\]
where the maximum is over all value profiles.
\end{lemma}

\begin{proof}
For every exact profile $\Pi$, the agreeing indices appear in increasing order of their asserted values. They therefore form a nondecreasing subsequence.

Conversely, let $T'\subseteq T$ induce a nondecreasing subsequence. Set $b_0 := 0$ and $b_q := n$. For each $a \in [q-1]$, set
\[
b_a := \max(\{x\in T' \mid A[x]\leq v_a\} \cup \{0\}).
\]
Then $0=b_0\leq b_1\leq \cdots \leq b_q = n$, and every index in $T'$ agrees with the resulting profile.
\end{proof}

Dilworth's theorem now extends this characterization to the decreasing pattern of length $k$.

\begin{definition}\label{def:exact-h-profile}
An \emph{$h$-profile} is an $h$-tuple
\[
\mathbf{\Pi} = (\Pi^{(1)}, \Pi^{(2)}, \ldots, \Pi^{(h)})
\]
of value profiles. An index $x$ agrees with $\mathbf{\Pi}$ if it agrees with at least one of its component profiles. For $T\subseteq [n]$, let $\agree_T(\mathbf{\Pi})$ denote the number of indices in $T$ that agree with $\mathbf{\Pi}$.
\end{definition}

\begin{lemma}\label{lem:profile-k-pattern-freeness}
For every $T\subseteq [n]$, the length of a longest $(k,k-1,\ldots,1)$-free subsequence of $A$ induced by $T$ is
\[
\max_{\mathbf{\Pi}}\agree_{T}(\mathbf{\Pi}),
\]
where the maximum is over all $(k-1)$-profiles.
\end{lemma}

\begin{proof}
Fix an $h$-profile $\mathbf{\Pi}$. Assign each agreeing index to any one of the component value profiles with which it agrees.
For each $t \in [h]$, the indices assigned to $\Pi^{(t)}$ form a nondecreasing subsequence by \cref{lem:profile-sortedness}.
Among any $h+1=k$ indices, at least two of them must be assigned to the same component value profile and therefore cannot form part of a decreasing subsequence. Hence, the indices agreeing with $\mathbf{\Pi}$ are $(k,k-1,\ldots,1)$-free.

Conversely, let $T'\subseteq T$ induce a $(k,k-1,\ldots,1)$-free subsequence. By Dilworth's theorem, $T'$ can be partitioned into at most $h = k-1$ nondecreasing subsequences, which we write as $T_1,\ldots,T_h$, by allowing empty subsequences. By \cref{lem:profile-sortedness}, each $T_t$ agrees with some value profile $\Pi^{(t)}$. Thus, every index in $T'$ agrees with the $h$-profile $(\Pi^{(1)},\Pi^{(2)},\ldots,\Pi^{(h)})$.
\end{proof}

We obtain the following consequence for arrays that are far from $(k,k-1,\ldots,1)$-free.

\begin{lemma} \label{lem:far-profile-bound}
    If $A$ is $\ep$-far from $(k,k-1,\ldots,1)$-free, then every $h$-profile $\mathbf{\Pi}$ satisfies
    \[
    \agree_{[n]}(\mathbf{\Pi}) \leq (1 - \ep)n.
    \]
\end{lemma}

\begin{proof}
    Suppose that some $h$-profile $\mathbf{\Pi}$ agrees with more than $(1-\ep)n$ indices. Keep the values at all agreeing indices. At every other index, use the value asserted by the first component value profile $\Pi^{(1)}$. The resulting array differs from $A$ on fewer than $\ep n$ indices. Moreover, its indices are covered by the $h$ nondecreasing sequences asserted by the component value profiles. It is therefore $(k,k-1,\ldots,1)$-free, which contradicts the assumption on $A$.
\end{proof}

As discussed in \cref{sec:overview}, there are too many value profiles to directly apply a union bound over them. We reduce their number by rounding each cut point to a part boundary.

\begin{definition}[Coarse profile]\label{def:coarse-h-profile}
A value profile is \emph{coarse} if all its cut points belong to
\[
\{0,L,2L,\ldots,n\}.
\]
A \emph{coarse $h$-profile} is an $h$-tuple of coarse value profiles.
\end{definition}

There are at most $(\ell+1)^r$ coarse value profiles. Indeed, only the $q-1$ internal cut points must be chosen, and there are at most $\ell+1$ choices for each of those. Hence, there are at most $(\ell+1)^{hr}$ coarse $h$-profiles.

The next lemma shows that rounding changes the agreement on only a few sampled indices. This is because each part contains exactly one sampled index.

\begin{lemma}\label{lem:rounding-h-profiles}
    For every set $S\subseteq [n]$ containing exactly one index from each part $P_j$, and every $h$-profile $\mathbf{\Pi}$, there is a coarse $h$-profile $\widehat{\mathbf{\Pi}}$ such that
    \[
    \agree_{S}(\mathbf{\Pi}) \leq \agree_{S}(\widehat{\mathbf{\Pi}}) + hr.
    \]
\end{lemma}

\begin{proof}
    Round each cut point of each component value profile down to its nearest part boundary. A value profile and its rounded version may assert different values only in a part containing one of its cut points. There are at most $h(q-1)\leq hr$ such parts, and each part contains exactly one sampled index. This completes the proof.
\end{proof}

We can now show that per-part sampling preserves farness.

\begin{lemma}\label{lem:monotone-farness-preservation}
    Suppose that $A$ is $\ep$-far from $(k,k-1,\ldots,1)$-free. Then, with probability at least $0.99$, the sampled array $B$ is $\ep/2$-far from $(k,k-1,\ldots,1)$-free.
\end{lemma}

\begin{proof}
    Fix a coarse $h$-profile $\widehat{\mathbf{\Pi}}$, and let $U$ be the set of indices of $A$ that agree with it. By \cref{lem:far-profile-bound}, $|U|\leq (1-\ep)n$.

    Applying \cref{lem:one-per-part-concentration} with $t=\ep/4$ gives
    \[
    \Pr\left[\agree_{S}(\widehat{\mathbf{\Pi}}) > \left(1 - \frac{3\ep}{4}\right)\ell\right] \leq 2\exp\left(-\frac{\ep^2 \ell}{8}\right).
    \]
Taking a union bound over all coarse $h$-profiles, the probability that this inequality fails for some coarse $h$-profile is at most
\[
2(\ell+1)^{hr} \exp\left(-\frac{\ep^2 \ell}{8}\right) \leq \frac{1}{100},
\]
where the last inequality follows from the choice of $\ell$.

Condition on the complementary event. Let $\mathbf{\Pi}$ be any $h$-profile, and let $\widehat{\mathbf{\Pi}}$ be the coarse $h$-profile given by \cref{lem:rounding-h-profiles}. The choice of $\ell$ also implies $hr \leq \frac{\ep^2 \ell}{8 \log 2} \leq \frac{\ep \ell}{4}$. Therefore,
\[
\agree_{S}(\mathbf{\Pi}) \leq \agree_{S}(\widehat{\mathbf{\Pi}}) + hr \leq \left(1 - \frac{\ep}{2}\right)\ell.
\]
By \cref{lem:profile-k-pattern-freeness} with $T = S$, every $(k,k-1,\ldots,1)$-free subsequence of $B$ has length at most $(1-\ep/2)\ell$. Hence, every $(k,k-1,\ldots,1)$-free repair of $B$ must change at least $\ep \ell/2$ entries. Thus, $B$ is $\ep/2$-far from $(k,k-1,\ldots,1)$-free.
\end{proof}

We now finish the analysis of \Cref{algo:k-pattern-sampled}. With probability at least $0.99$, the sampled array is $\ep/2$-far. Conditioned on this, the tester $\mathsf{T}$ rejects with probability at least $4/5$. Thus, the rejection probability is at least $0.99 \cdot (4/5) > 2/3$.

The argument applies to any tester $\mathsf{T}$ for $\pi$-freeness.
If $\mathsf{T}$ is nonadaptive/one-sided, so is the resulting tester, since the sampling does not depend on the values of $A$, and every sampled subarray of a $\pi$-free array is $\pi$-free.

Since
\[
\ell = O\left(\frac{kr}{\ep^2} \log(\frac{kr}{\ep})\right),
\]
the bounds in \cref{prop:known-monotone-tester-unbounded} prove \cref{thm:informal-monotone-tester}.

The same result holds for $(1,2,\ldots,k)$-freeness by reversing the order of the values.

\begin{remark}
Sortedness is precisely $(2,1)$-freeness. Taking $k=2$ in \Cref{thm:informal-monotone-tester} and using an optimal one-sided sortedness tester as $\mathsf{T}$, such as the tester of Chakrabarty and Seshadhri~\cite{ChakrabartyS13a}, gives a tester for sortedness of bounded-range arrays with query and time complexity $O_{\ep}(\log r)$.

For fixed $\ep$, this matches the sortedness bound of \cite{PallavoorRV18}. The dependence on $r$ is optimal for sufficiently small constant $\ep$ by \cref{rem:lower-bounds}.
\end{remark}

\begin{remark}[Lower bounds for monotone patterns] \label{rem:lower-bounds}
    Fix $k\geq 2$ and a sufficiently small constant $\ep$. For $n\geq r$, testing freeness of a monotone pattern of length $k$ on arrays with at most $r$ distinct values requires $\Omega_k(\log r)$ queries, even for adaptive two-sided testers~\cite{F04}. Nonadaptive one-sided testers require $\Omega_k((\log r)^{\floor{\log_2 k}})$ queries~\cite{Ben-EliezerCLW19}.

    We first explain how to extend any hard instance of length $m\leq r$ from either of these lower bound constructions to a hard instance of length $n$. Repeat each entry in the original hard instance either $\floor{n/m}$ or $\ceil{n/m}$ times consecutively to form a block, choosing the block sizes in advance so they sum to $n$. As in \cref{fn:nondivisibility}, a $\pi$-free array remains $\pi$-free under this repetition. Conversely, from any $\pi$-free repair of the longer array, take any one value from each block, choosing the original value if it is still present. This gives a $\pi$-free repair of the original array.

    Each changed entry in that repair accounts for at least $\floor{n/m}$ changes in the longer array. Thus, an $\ep$-far array becomes at least $\ep/2$-far, since $\floor{n/m}\geq n/(2m)$.
    
    Any query to the longer array can be simulated by one query to the original array -- this will allow us to transfer the lower bounds on the original array to the longer array.

    For the nonadaptive bound, start with the length-$r$ permutations of~\cite[Theorem~I.2]{Ben-EliezerCLW19}, which are $1/(4k)$-far from $(1,2,\ldots,k)$-free. Their bound is for finding a $(1,2,\ldots,k)$-appearance. It applies to one-sided testing because if the queried entries, read in increasing index order, form a $\pi$-free subsequence, we can repeat their values to fill the gaps and obtain a $\pi$-free array with the same query answers. The completion uses at most $r$ distinct values. We then use the repetition above to get length $n$. Hence, the existence of a nonadaptive one-sided tester for $(1,2,\ldots,k)$-freeness on the longer array that makes $q$ queries implies the existence of a $q$-query nonadaptive one-sided tester for $(1,2,\ldots,k)$-freeness on the length-$r$ hard instances from~\cite{Ben-EliezerCLW19}, since any query to the longer array can be simulated by one query to the original array. This establishes the $\Omega_k((\log r)^{\floor{\log_2 k}})$ lower bound.

    For the adaptive bound, start with a hard sortedness instance of length $s = \floor{r/(k-1)}$ from~\cite{F04}. We may map its values to $(0,1)$ in a consistent way (using a fixed increasing map), and append $k-2$ constant blocks of length $s$ with values $-1,-2,\ldots,-(k-2)$. If the input is sorted, a decreasing subsequence uses at most one entry from the original instance and one from each of the new blocks. If the input is far from sorted, a repair must either change an entire new block, or change at least one entry of every inversion in the original instance. Otherwise, an unchanged inversion and one unchanged entry from each new block together form a $(k,k-1,\ldots,1)$-appearance. Thus the array is still far for fixed $k$, and its length $(k-1)s$ is at most $r$. We can then repeat its entries as above to reach length $n$. Since $\log s = \Theta(\log r)$ for fixed $k$, we get the lower bound $\Omega_k(\log r)$ for instances of any length $n\geq r$, as in the nonadaptive case. Negating the values proves the same lower bound for testing $(1,2,\ldots,k)$-freeness as well.
\end{remark}


\section{Testing general pattern freeness on bounded-range arrays}\label{sec:general-patterns-farness-preservation}

In this section, we prove the domain reduction theorem, \Cref{thm:informal-range-reduction}, and then use it to prove \Cref{thm:informal-general-pattern}, by running the following tester for arrays of unrestricted range.

\begin{prop}\cite{NewmanV24}\label{prop:known-general-tester-unbounded}
	For every $k\geq 2$, pattern $\pi\in\mathcal{S}_k$, and $\ep\in (0,1)$, there is a one-sided adaptive tester for $\pi$-freeness of a real-valued array of length $n$ with query complexity
	\[
	\widetilde{O}_{k,\ep}\!\left(
	\left(\frac{k}{\ep}\right)^{\Theta(\log\log n)}
	n^{k/\log\log\log n}
	\right).
	\]
	After constant amplification, the tester rejects every $\ep$-far array with probability at least $4/5$.
\end{prop}

Set $D:=\sum_{a=0}^{k-1}r^a$. Choose an integer $\ell$ satisfying
\[
\frac{\ep^2\ell}{8}
\geq
D\log\big((D+1)(\ell+1)\big)+\log 200.
\]
Since $D\leq 2r^{k-1}$, we may take
\[
\ell
=
O\!\left(
\frac{kr^{k-1}}{\ep^2}
\log\left(\frac{2r}{\ep}\right)
\right).
\]

The tester is given in \Cref{algo:general-pattern-sampled}.

\begin{algorithm}[ht]
	\SetAlgoNoLine
	\SetKw{KwRet}{Return}
	\caption{A bounded-range tester for $\pi$-freeness}\label{algo:general-pattern-sampled}
	\KwIn{Query access to a real-valued array $A$ of length $n$; an upper bound $r$ on the number of distinct values; a pattern $\pi\in\mathcal{S}_k$; a distance parameter $\ep\in(0,1)$; a $\pi$-freeness tester $\mathsf{T}$ amplified to error at most $1/5$.}
	\KwOut{Accept with probability at least $2/3$ if $A$ is $\pi$-free, and reject with probability at least $2/3$ if $A$ is $\ep$-far.}
	
	Partition $[n]$ into $\ell$ equal consecutive parts $P_1,P_2,\ldots,P_\ell$. Recall that we may assume that $\ell$ divides $n$ without loss of generality, by \cref{fn:nondivisibility}.
	
	Let $B$ be the array obtained by sampling one index uniformly from each part, but do not draw these samples in advance.
	
	Run $\mathsf{T}$ on $B$ with distance parameter $\ep/2$. When $\mathsf{T}$ first queries $B[t]$, sample $s_t$ uniformly from $P_t$, query $A[s_t]$, and store the answer.
	
	\KwRet{the output of $\mathsf{T}$}.
\end{algorithm}

If $A$ is $\pi$-free, then so is $B$. Thus the amplified tester $\mathsf{T}$ accepts with probability at least $4/5$, and always accepts if it is one-sided.

We next prove soundness, using the convention of \cref{fn:nondivisibility}, so that $\ell$ divides the working length $n$. Partition $[n]$ into equal consecutive parts $P_1,\ldots,P_\ell$, each of length $L=n/\ell$, and sample one index $s_j$ uniformly from each $P_j$. Let $S:=\{s_1,\ldots,s_\ell\}$, and let $B$ be the subarray induced by $S$.

The algorithm draws a sample only when it is queried. For the analysis, however, we may imagine that all the samples are drawn in advance. This does not change their distribution.

We use the per-part concentration bound from \cref{lem:one-per-part-concentration}. It holds for every fixed set $U\subseteq[n]$, regardless of the pattern.

Let the distinct values of $A$ be $v_1<\cdots<v_q$, where $q\leq r$, and identify $v_a$ with the symbol $a\in[q]$. As discussed in \cref{sec:overview}, a prefix profile records which proper prefixes of a $\pi$-appearance have already occurred.

A sequence $(a_1,\ldots,a_k)\in[q]^k$ \emph{realizes $\pi$} if its entries are distinct and $a_s<a_t$ if and only if $\pi(s)<\pi(t)$. Let $\mathcal{U}_{\pi,q}$ contain all proper prefixes of sequences realizing $\pi$, always including the empty prefix, even when $q < k$. Set $D_{\pi,q}:=\abs{\mathcal{U}_{\pi,q}}$. Since every such prefix has length at most $k-1$,
\[
D_{\pi,q}
\leq
\sum_{a=0}^{k-1}q^a
\leq
D.
\]

For $R\subseteq\mathcal{U}_{\pi,q}$ and $a\in[q]$, say that $a$ \emph{completes a $\pi$-appearance from $R$} if $ua$ realizes $\pi$ for some $u\in R$. If this does not happen, define
\[
\upd(R,a)
:=
R\cup\{ua\in\mathcal{U}_{\pi,q}\mid u\in R\}.
\]
The symbol $a$ is \emph{stable at $R$} if it does not complete a $\pi$-appearance from $R$ and $\upd(R,a)=R$.

\begin{definition}[Prefix profile]\label{def:prefix-profile}
	A \emph{prefix profile} is a tuple
	\[
	\Pi=(R_0,R_1,\ldots,R_s;c_0,c_1,\ldots,c_{s+1})
	\]
	such that $s\leq D_{\pi,q}$,
	\[
	R_0=\{\varnothing\}
	\subsetneq
	R_1
	\subsetneq
	\cdots
	\subsetneq
	R_s
	\subseteq
	\mathcal{U}_{\pi,q},
	\]
	and its cut points are integers satisfying
	\[
	0=c_0\leq c_1\leq\cdots\leq c_s\leq c_{s+1}=n.
	\]
	The indices $c_0,\ldots,c_{s+1}$ are the \emph{cut points} of $\Pi$. An index $x\in(c_h,c_{h+1}]$ agrees with $\Pi$ if the symbol corresponding to $A[x]$ is stable at $R_h$. For $T\subseteq[n]$, let $\agree_T(\Pi)$ be the number of indices in $T$ that agree with $\Pi$.
\end{definition}

The next lemma relates prefix profiles to $\pi$-free subsequences.

\begin{lemma}\label{lem:prefix-profile-characterization}
	The indices agreeing with any prefix profile form a $\pi$-free subsequence. Conversely, every $\pi$-free set $T\subseteq[n]$ has a prefix profile $\Pi_T$ such that
	\[
	\agree_T(\Pi_T)\geq\abs{T}-D_{\pi,q}.
	\]
\end{lemma}

\begin{proof}
	Fix a prefix profile $\Pi$ and scan the indices that agree with $\Pi$ from left to right. While scanning the interval $(c_h,c_{h+1}]$, every prefix seen so far belongs to $R_h$. This is true at the beginning as $R_0=\{\varnothing\}$. An agreeing symbol is stable at $R_h$, so it neither completes a $\pi$-appearance nor creates a prefix outside $R_h$. Thus, the claim remains true throughout the interval. Since $R_h\subseteq R_{h+1}$, it also remains true in the next interval. Hence, by induction on $h$, the agreeing indices are $\pi$-free.
	
	Conversely, let $T=\{t_1<\cdots<t_p\}$, and scan its symbols from left to right. Let $Q_j$ be the set of proper prefixes seen after the first $j$ symbols, with $Q_0=\{\varnothing\}$. Since $T$ is $\pi$-free, no symbol completes a $\pi$-appearance. Moreover, $Q_0\subseteq Q_1\subseteq\cdots\subseteq Q_p$.
	Hence, these sets can change at most $D_{\pi,q}$ times.
	
	Let $j_1<\cdots<j_s$ be the steps at which the set changes. Set $c_0 = 0$, $c_h = t_{j_h}$ for $h \in [s]$, and set $c_{s+1} = n$. Also set $R_0 = Q_0$ and $R_h = Q_{j_h}$ for $h \in [s]$. Every index of $T$ other than $t_{j_1},\ldots,t_{j_s}$ is read when the seen prefix set does not change. It therefore agrees with the resulting profile. Since $s \leq D_{\pi,q}$, the claim follows.
\end{proof}

Hamming distance and deletion distance are equal for permutation-pattern freeness on arrays, as recalled in \cref{sec:prelims}. Therefore, every $\pi$-free subsequence of an $\ep$-far array has length at most $(1-\ep)n$. It follows that no prefix profile can agree with too many entries of a far array.

\begin{lemma}\label{lem:far-prefix-profile-bound}
	If $A$ is $\ep$-far from $\pi$-free, then every prefix profile $\Pi$ satisfies
	\[
	\agree_{[n]}(\Pi)\leq(1-\ep)n.
	\]
\end{lemma}

\begin{proof}
	By \cref{lem:prefix-profile-characterization}, the indices agreeing with $\Pi$ form a $\pi$-free subsequence. If there were more than $(1-\ep)n$ such indices, then $A$ could be made $\pi$-free by changing fewer than $\ep n$ entries, a contradiction.
\end{proof}

We now round the cut points to part boundaries.

\begin{definition}[Coarse prefix profile]\label{def:coarse-prefix-profile}
	A prefix profile is \emph{coarse} if all its cut points belong to
	\[
	\{0,L,2L,\ldots,n\}.
	\]
\end{definition}

\begin{observation}\label{obs:coarse-prefix-profile-count}
	There are at most $\big((D+1)(\ell+1)\big)^D$ coarse prefix profiles.
\end{observation}

To specify the chain $R_0\subsetneq \cdots \subsetneq R_s$, record when each nonempty proper prefix first appears, or record that it never appears.
Each step adds a prefix, so these choices also determine $s$. There
are therefore at most $(D+1)^D$ possible chains. Each profile has
at most $D$ internal cut points, with at most $\ell+1$ choices for
each cut point.

We now show that sampling one index from each part preserves farness.

\begin{lemma}\label{lem:general-farness-preservation}
Suppose that $A$ is $\ep$-far from $\pi$-free. Then, with probability
at least $0.99$, the sampled array $B$ is $\ep/2$-far from $\pi$-free.
\end{lemma}

\begin{proof}
Fix a coarse prefix profile $\widehat{\Pi}$. By
\cref{lem:far-prefix-profile-bound}, it agrees with at most
$(1-\ep)n$ indices of $A$. Applying
\cref{lem:one-per-part-concentration} with $t=\ep/4$ gives
\[
\Pr\insquare{
    \agree_S(\widehat{\Pi})
    >
    \inparen{1-\frac{3\ep}{4}}\ell
}
\leq
2\exp\inparen{-\frac{\ep^2\ell}{8}}.
\]

Taking a union bound over all coarse prefix profiles $\widehat{\Pi}$, the probability
that any $\agree_{S}(\widehat{\Pi})$ exceeds $(1-3\ep/4)\ell$ is at most
\[
2\big((D+1)(\ell+1)\big)^D
\exp\inparen{-\frac{\ep^2\ell}{8}}
\leq \frac{1}{100}.
\]
Thus, with probability at least $0.99$, every coarse prefix profile
agrees with at most $(1-3\ep/4)\ell$ sampled indices. We condition on this event and proceed.

Let $T$ be any $\pi$-free subsequence of $B$. We identify its indices
with the corresponding subset of $S$. By
\cref{lem:prefix-profile-characterization}, there is a prefix profile
$\Pi_T$ that agrees with at least $\abs{T}-D_{\pi,q}$ indices of $T$.
Round each cut point of $\Pi_T$ down to its nearest part
boundary, and call the resulting coarse profile $\widehat{\Pi}_T$.

Rounding a cut point changes the profile only within the part
containing that cut point. Each part contains exactly one sampled index, so
rounding can affect at most $D_{\pi,q}\leq D$ sampled indices.
Therefore,
\[
\abs{T}
\leq \agree_S(\Pi_T)+D_{\pi,q}
\leq \agree_S(\widehat{\Pi}_T)+2D.
\]
The choice of $\ell$ gives $2D\leq\ep\ell/4$. Since
$\widehat{\Pi}_T$ is a coarse profile, we have
\[
\abs{T}
\leq \inparen{1-\frac{3\ep}{4}}\ell+2D
\leq \inparen{1-\frac{\ep}{2}}\ell.
\]
Thus every $\pi$-free subsequence of $B$ has length at most
$(1-\ep/2)\ell$. Any $\pi$-free repair of $B$ must therefore change
at least $\ep\ell/2$ entries, so $B$ is $\ep/2$-far from $\pi$-free.
\end{proof}

We now finish the analysis of \cref{algo:general-pattern-sampled}.
Suppose that $A$ is $\ep$-far from $\pi$-free. By
\cref{lem:general-farness-preservation}, $B$ is $\ep/2$-far from $\pi$-free with
probability at least $0.99$. Conditioned on this, the
tester $\mathsf{T}$ will reject with probability at least $4/5$. Hence, the overall rejection
probability is at least $0.99\cdot(4/5)>2/3$.

The tester runs on an array of length $\ell$ with distance parameter
$\ep/2$. The first query to a position of $B$ requires one query to
$A$ and constant additional time. Later queries to the same position
can use the same stored answer. This gives the query and time bounds in
\cref{thm:informal-range-reduction}.

As explained in \cref{sec:monotone}, this argument applies to any tester $\mathsf{T}$ for $\pi$-freeness. It preserves nonadaptivity and one-sided error whenever the original tester has these properties.
This completes the proof of \cref{thm:informal-range-reduction}.

Applying this domain reduction to the tester from \cref{prop:known-general-tester-unbounded} proves \cref{thm:informal-general-pattern}.

For the general-pattern query bound, let $\eta = \ep/2$ and $\ell = O(kr^{k-1} \ep^{-2} \log(2r/\ep))$. Substituting into \cref{prop:known-general-tester-unbounded} gives
\[
\widetilde{O}_{k,\eta}\left((k/\eta)^{\Theta(\log \log \ell)} \ell^{k/\log \log \log \ell}\right).
\]
For fixed $k$ and $\ep$, this is $r^{o(1)}$. For $k = 3$, applying the corresponding polylogarithmic testers~\cite{NewmanRRS19,Zhang24} gives the sharper bound stated in \cref{thm:informal-general-pattern}.


\section*{AI Disclosure}
We used Google Gemini 3.1 in the initial stages of the project to get feedback on our early manuscripts. Specifically, the idea of value profiles for sortedness testing as described in \cref{sec:overview} came up in these interactions.


\bibliography{ref_arxiv_v1}

@article{Dilworth50,
 author={Robert P. Dilworth},
 title={A Decomposition Theorem for Partially Ordered Sets},
 journal={Annals of Mathematics},
 volume={51}, number={1}, pages={161--166}, year={1950},
 doi={10.2307/1969503}
}

@article{Hoeffding63,
 author={Wassily Hoeffding},
 title={Probability Inequalities for Sums of Bounded Random Variables},
 journal={Journal of the American Statistical Association},
 volume={58}, number={301}, pages={13--30}, year={1963},
 doi={10.1080/01621459.1963.10500830}
}

@article{NewmanV24,
	author       = {Ilan Newman and
	Nithin Varma},
	title        = {Strongly Sublinear Algorithms for Testing Pattern Freeness},
	journal      = {TheoretiCS},
	volume       = {3},
	year         = {2024},
	url          = {https://doi.org/10.46298/theoretics.24.1},
	doi          = {10.46298/THEORETICS.24.1},
	bibsource    = {dblp computer science bibliography, https://dblp.org}
}

@article{NewmanRRS19,
	author       = {Ilan Newman and
	Yuri Rabinovich and
	Deepak Rajendraprasad and
	Christian Sohler},
	title        = {Testing for forbidden order patterns in an array},
	journal      = {Random Struct. Algorithms},
	volume       = {55},
	number       = {2},
	pages        = {402--426},
	year         = {2019},
	url          = {https://doi.org/10.1002/rsa.20840},
	doi          = {10.1002/RSA.20840},
	bibsource    = {dblp computer science bibliography, https://dblp.org}
}

@inproceedings{Ben-EliezerCLW19,
  author       = {Omri Ben{-}Eliezer and
                  Cl{\'{e}}ment L. Canonne and
                  Shoham Letzter and
                  Erik Waingarten},
  editor       = {David Zuckerman},
  title        = {Finding Monotone Patterns in Sublinear Time},
  booktitle    = {60th {IEEE} Annual Symposium on Foundations of Computer Science, {FOCS}
                  2019, Baltimore, Maryland, USA, November 9-12, 2019},
  pages        = {1457--1482},
  publisher    = {{IEEE} Computer Society},
  year         = {2019},
  url          = {https://doi.org/10.1109/FOCS.2019.00089},
  doi          = {10.1109/FOCS.2019.00089},
  bibsource    = {dblp computer science bibliography, https://dblp.org}
}

@inproceedings{Ben-EliezerLW22,
  author       = {Omri Ben{-}Eliezer and
                  Shoham Letzter and
                  Erik Waingarten},
  editor       = {Miko{\l}aj Boja{\'n}czyk and
                  Emanuela Merelli and
                  David P. Woodruff},
  title        = {Finding Monotone Patterns in Sublinear Time, Adaptively},
  booktitle    = {49th International Colloquium on Automata, Languages, and Programming,
                  {ICALP} 2022, Paris, France, July 4-8, 2022},
  series       = {LIPIcs},
  volume       = {229},
  pages        = {17:1--17:19},
  publisher    = {Schloss Dagstuhl - Leibniz-Zentrum f{\"{u}}r Informatik},
  year         = {2022},
  url          = {https://doi.org/10.4230/LIPIcs.ICALP.2022.17},
  doi          = {10.4230/LIPICS.ICALP.2022.17},
  bibsource    = {dblp computer science bibliography, https://dblp.org}
}

@inproceedings{NewmanV21,
  author       = {Ilan Newman and
                  Nithin Varma},
  editor       = {Nikhil Bansal and
                  Emanuela Merelli and
                  James Worrell},
  title        = {New Sublinear Algorithms and Lower Bounds for {LIS} Estimation},
  booktitle    = {48th International Colloquium on Automata, Languages, and Programming,
                  {ICALP} 2021, Glasgow, Scotland (Virtual Conference), July 12-16,
                  2021},
  series       = {LIPIcs},
  volume       = {198},
  pages        = {100:1--100:20},
  publisher    = {Schloss Dagstuhl - Leibniz-Zentrum f{\"{u}}r Informatik},
  year         = {2021},
  url          = {https://doi.org/10.4230/LIPIcs.ICALP.2021.100},
  doi          = {10.4230/LIPICS.ICALP.2021.100},
  bibsource    = {dblp computer science bibliography, https://dblp.org}
}

@article{PallavoorRV18,
  author       = {Ramesh Krishnan S. Pallavoor and
                  Sofya Raskhodnikova and
                  Nithin Varma},
  title        = {Parameterized Property Testing of Functions},
  journal      = {{ACM} Trans. Comput. Theory},
  volume       = {9},
  number       = {4},
  pages        = {17:1--17:19},
  year         = {2018},
  url          = {https://doi.org/10.1145/3155296},
  doi          = {10.1145/3155296},
  bibsource    = {dblp computer science bibliography, https://dblp.org}
}

@inproceedings{ChakrabartyS13a,
  author       = {Deeparnab Chakrabarty and
                  C. Seshadhri},
  editor       = {Dan Boneh and
                  Tim Roughgarden and
                  Joan Feigenbaum},
  title        = {Optimal bounds for monotonicity and {L}ipschitz testing over hypercubes
                  and hypergrids},
  booktitle    = {Symposium on Theory of Computing Conference, {STOC}'13, Palo Alto, CA,
                  USA, June 1-4, 2013},
  pages        = {419--428},
  publisher    = {{ACM}},
  year         = {2013},
  url          = {https://doi.org/10.1145/2488608.2488661},
  doi          = {10.1145/2488608.2488661},
  bibsource    = {dblp computer science bibliography, https://dblp.org}
}

@article{F04,
  author       = {Eldar Fischer},
  title        = {On the strength of comparisons in property testing},
  journal      = {Inf. Comput.},
  volume       = {189},
  number       = {1},
  pages        = {107--116},
  year         = {2004},
  url          = {https://doi.org/10.1016/j.ic.2003.09.003},
  doi          = {10.1016/J.IC.2003.09.003}
  }

@inproceedings{B18,
  author       = {Aleksandrs Belovs},
  editor       = {Eric Blais and
                  Klaus Jansen and
                  Jos{\'{e}} D. P. Rolim and
                  David Steurer},
  title        = {Adaptive Lower Bound for Testing Monotonicity on the Line},
  booktitle    = {Approximation, Randomization, and Combinatorial Optimization. Algorithms
                  and Techniques, {APPROX/RANDOM} 2018, Princeton, NJ, USA, August 20-22,
                  2018},
  series       = {LIPIcs},
  volume       = {116},
  pages        = {31:1--31:10},
  publisher    = {Schloss Dagstuhl - Leibniz-Zentrum f{\"{u}}r Informatik},
  year         = {2018},
  url          = {https://doi.org/10.4230/LIPIcs.APPROX-RANDOM.2018.31},
  doi          = {10.4230/LIPICS.APPROX-RANDOM.2018.31}
  }

@article{EKKRV00,
  author       = {Funda Erg{\"{u}}n and
                  Sampath Kannan and
                  Ravi Kumar and
                  Ronitt Rubinfeld and
                  Mahesh Viswanathan},
  title        = {Spot-Checkers},
  journal      = {J. Comput. Syst. Sci.},
  volume       = {60},
  number       = {3},
  pages        = {717--751},
  year         = {2000},
  url          = {https://doi.org/10.1006/jcss.1999.1692},
  doi          = {10.1006/JCSS.1999.1692}
}

@article{BKR20,
author = {Black, Hadley and Kalemaj, Iden and Raskhodnikova, Sofya},
title = {Isoperimetric inequalities for real-valued functions with applications to monotonicity testing},
journal = {Random Structures \& Algorithms},
volume = {65},
number = {1},
pages = {191--219},
doi = {10.1002/rsa.21211},
url = {https://onlinelibrary.wiley.com/doi/abs/10.1002/rsa.21211},
eprint = {https://onlinelibrary.wiley.com/doi/pdf/10.1002/rsa.21211},
year = {2024}
}

@article{JhaR13,
  author       = {Madhav Jha and
                  Sofya Raskhodnikova},
  title        = {Testing and Reconstruction of {L}ipschitz Functions with Applications
                  to Data Privacy},
  journal      = {{SIAM} J. Comput.},
  volume       = {42},
  number       = {2},
  pages        = {700--731},
  year         = {2013},
  url          = {https://doi.org/10.1137/110840741},
  doi          = {10.1137/110840741}
  }

@inproceedings{LahiriNV22,
  author       = {Abhiruk Lahiri and
                  Ilan Newman and
                  Nithin Varma},
  editor       = {Karl Bringmann and
                  Timothy M. Chan},
  title        = {Parameterized Convexity Testing},
  booktitle    = {5th Symposium on Simplicity in Algorithms, {SOSA}@{SODA} 2022, Virtual
                  Conference, January 10-11, 2022},
  pages        = {174--181},
  publisher    = {{SIAM}},
  year         = {2022},
  url          = {https://doi.org/10.1137/1.9781611977066.12},
  doi          = {10.1137/1.9781611977066.12}
  }

@inproceedings{BC18,
author = {Ben-Eliezer, Omri and Canonne, Cl{\'e}ment L.},
title = {Improved bounds for testing forbidden order patterns},
year = {2018},
isbn = {9781611975031},
publisher = {Society for Industrial and Applied Mathematics},
address = {USA},
booktitle = {Proceedings of the Twenty-Ninth Annual {ACM}-{SIAM} Symposium on Discrete Algorithms},
pages = {2093--2112},
numpages = {20},
location = {New Orleans, Louisiana},
series = {SODA '18}
}

@inproceedings{ChakrabartyS19,
  author       = {Deeparnab Chakrabarty and
                  C. Seshadhri},
  editor       = {Avrim Blum},
  title        = {Adaptive {B}oolean Monotonicity Testing in Total Influence Time},
  booktitle    = {10th Innovations in Theoretical Computer Science Conference, {ITCS}
                  2019, San Diego, California, USA, January 10-12, 2019},
  series       = {LIPIcs},
  volume       = {124},
  pages        = {20:1--20:7},
  publisher    = {Schloss Dagstuhl - Leibniz-Zentrum f{\"{u}}r Informatik},
  year         = {2019},
  url          = {https://doi.org/10.4230/LIPIcs.ITCS.2019.20},
  doi          = {10.4230/LIPICS.ITCS.2019.20}
  }

@article{Zhang24,
  author = {Xiaojin Zhang},
  title = {Improved Algorithm for Permutation Testing},
  journal = {Theoretical Computer Science}, volume = {986},
  pages = {114316}, year = {2024},
  doi = {10.1016/j.tcs.2023.114316},
  eprint = {2006.08473}, archivePrefix = {arXiv},
  url = {https://doi.org/10.1016/j.tcs.2023.114316}
}
\end{document}